\documentclass[journal]{IEEEtran}
\usepackage{textgreek}
\usepackage{amsmath}
\usepackage{graphicx}
\usepackage{amssymb}
\usepackage{url}
\usepackage{xcolor}
\usepackage{float}

\definecolor{ieeeblue}{RGB}{0,82,136}

\usepackage[colorlinks=true,
            linkcolor=ieeeblue,
            citecolor=ieeeblue,
            urlcolor=ieeeblue,
            bookmarks=true,
            pdftitle={Deep Learning-Based Automated Parameter Extraction for Sub-60 mV/dec HfSiO-Based Negative-Capacitance Field-Effect Transistors},
            pdfauthor={Vivek Chowdhury, Aranya Saha, Archishman Sarker Arghya, Mohsinur Rahman Adnan}]{hyperref}
\usepackage{orcidlink} 

\usepackage[backend=biber, style=ieee, doi=true, isbn=false, url=false]{biblatex}
\DeclareFieldFormat{doi}{doi: \href{https://doi.org/#1}{#1}}

\begin{document}

\title{Deep Learning-Based Automated Parameter Extraction for Sub-60 mV/dec HfSiO-Based Negative-Capacitance Field-Effect Transistors}

\author{Vivek~Chowdhury\textsuperscript{*}\orcidlink{0009-0006-6180-8398},
        Aranya~Saha\textsuperscript{*}\orcidlink{0009-0003-3566-9097},
        Archishman~Sarkar\textsuperscript{*}\orcidlink{0009-0001-4278-0469},
        and~Md~Mohsinur~Rahman~Adnan~\orcidlink{0000-0002-3333-1514}
        
\thanks{*V. Chowdhury, A. Saha, and A. Sarkar contributed equally to this work.}
\thanks{V. Chowdhury, A. Sarkar, and M. M. R. Adnan are with the Department of Electrical and Electronic Engineering, Bangladesh University of Engineering and Technology (BUET), Dhaka, Bangladesh (e-mail: vivekchybuet031@gmail.com; archishmansarkar051@gmail.com; mmradnan@eee.buet.ac.bd).}
\thanks{A. Saha is with the Department of Electrical and Computer Engineering, University of Maryland, College Park, MD, USA (e-mail: aranya@umd.edu).}
}

\markboth{ }%
{Chowdhury \MakeLowercase{\textit{et al.}}: Automated Inverse Design of NCFETs via Deep Learning}

\maketitle

\begin{abstract}
Negative-capacitance field-effect transistors (NCFETs) offer a promising route toward
sub-60~mV/decade switching, but identifying stable, hysteresis-free configurations requires
optimization of several strongly coupled design parameters, making conventional sweep-based
design computationally expensive. We present a deep learning-based automated
parameter-extraction framework for ultra-thin HfSiO-based NCFETs. An experimentally
calibrated compact model generates transfer and voltage-amplification characteristics from
five primary design parameters ($L_\text{g}$, $t_\text{FE}$, EOT, $N_\text{A}$, $V_\text{fb}$) with doping-dependent mobility, $\mu$ and threshold voltage, $V_\text{th}$ using capacitance-matching and sub-Boltzmann filters to retain 100\,000 stable, sub-60~mV/decade devices. Six input channels, formed from
$V_\text{GS}$, $I_\text{D}$, and $A_\text{V}$ at $V_\text{D}=0.5$ and $1.0$~V, feed a
multi-scale one-dimensional residual convolutional neural network that regresses the five
parameters together with auxiliary parameters $\mu$ and $V_\text{th}$. On a
10\,000-device held-out test set, the framework achieves coefficient-of-determination values
($R^2$) above 0.99 for all seven targets at sampling densities of 50, 20, 10, and 5 points
per curve, a tenfold reduction in sampling density costing training epochs rather than
extraction fidelity. Returning the predicted parameters to the compact model reproduces the
characteristics to within $4.2\%$ in $I_\text{D}$ and $0.9\%$ in $A_\text{V}$ and the
subthreshold swing to within $0.33$~mV/decade, leaving every reconstructed device below the
Boltzmann limit. A steep-slope NCFET can therefore be designed directly from as few as five
$I_\text{D}$--$V_\text{GS}$ and $A_\text{V}$--$V_\text{GS}$ points at two drain biases,
removing the trial-and-error sweeps of conventional design.
\end{abstract}


\IEEEpeerreviewmaketitle

\section{Introduction}
\IEEEPARstart{N}{EGATIVE-CAPACITANCE} field-effect transistors (NCFETs) have gained significant attention as a promising pathway to overcome the fundamental 60 mV/dec Boltzmann limit on subthreshold swing ($SS$) in conventional MOSFETs~\cite{salahuddin2008nano}. By integrating a CMOS compatible and scalable ferroelectric (FE) gate insulator such as HfZrO$_2$ (HZO)~\cite{hzo_ref}, Si-doped HfO$_2$ (HfSiO)~\cite{hfsio_ref}, Al-doped HfO$_2$ (HfAlO)~\cite{hfalo_ref}, and La-doped HfO$_2$~\cite{lahfo_ref} into the MOSFET gate stack, the negative capacitance effect amplifies the internal gate voltage, enabling steep-slope switching at reduced supply voltages. This internal amplification also boosts drive current without altering carrier transport, making NCFETs highly attractive for ultra-low-power operation including logic circuits~\cite{wong2019proc, khan2011apl, samal2021micro}, memory devices where improved $SS$ extends multi-level cell reliability and reduces write energy~\cite{Venu2023}, hardware security~\cite{Kadiyam2025results}, and neuromorphic computing~\cite{ajayan2022micro}.

Realizing reliable sub-60~mV/dec $SS$ requires careful optimization of structural parameters and conventional TCAD-based design involves random parameter sweeps; a trial and error process that is both computationally expensive and highly inconvenient at scale. In this context, machine learning (ML)-based frameworks for automatic parameter extraction have recently emerged across related transistor technologies, including Berkeley short-channel insulated gate field-effect transistor model - common multi-gate (BSIM-CMG) extraction using cascaded inverse--forward artificial neural networks (ANNs) and physics-aware variants~\cite{singhal2024ted}, deep learning (DL)-based extraction for 10-nm FinFETs~\cite{kao2022ted}, single-network global $I$--$V$ and $C$--$V$ extraction for gate-all-around field-effect transistors (GAAFETs)~\cite{chen2024sse}, advanced SPICE model for high electron mobility transistor (ASM-HEMT) $I$--$V$ extraction~\cite{chavez2022edl}, and automated extraction of mobility and defect profiles in 2D transistors, which reaches coefficient of determination values ($R^2$) $>0.99$ with reduced training data via surrogate pre-training~\cite{bennett2025arxiv}. Despite this progress, to the best of our knowledge, no dedicated framework exists for automated parameter extraction or inverse design specifically targeting sub-60~mV/decade, hysteresis-free NCFETs.

To address this gap, we present a DL framework for extracting the parameters of ultra-thin HfSiO-based NCFETs. A physics-based compact model maps five primary device parameters ($L_\text{g}$, $t_\text{FE}$, EOT, $N_\text{A}$, and $V_\text{fb}$) with two auxiliary parameters ($\mu$ and $V_\text{th}$) to the corresponding $I_\text{D}$--$V_\text{GS}$ and $A_\text{V}$--$V_\text{GS}$ characteristics for two different drain voltages. The training data are generated under a capacitance-matching condition to exclude unstable and hysteretic configurations, retaining only devices with $SS$~$<$~60~mV/decade. Using the resulting $I_\text{D}$--$V_\text{GS}$ and $A_\text{V}$--$V_\text{GS}$ characteristics for different drain voltages, the proposed 1-D convolutional regression network recovers the five primary design parameters with two auxiliary targets. Across multiple transfer-curve sampling densities, the framework yields $R^2$ above 0.99 for all device parameters.

\section{Device Model and Deep Learning Framework}
\begin{figure}[!h]
    \centering
    \includegraphics[width=\linewidth]{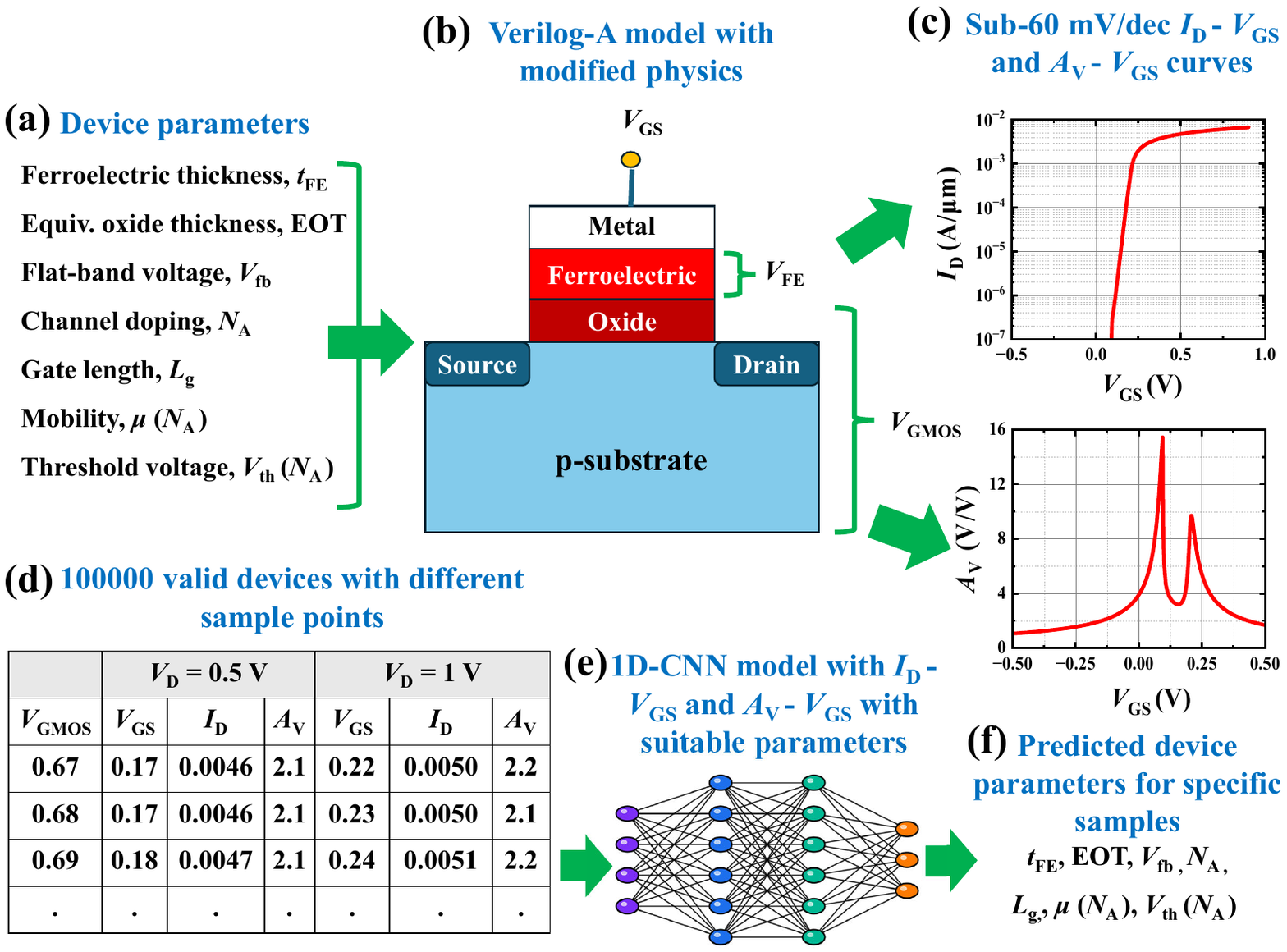}
    \caption{Overview of the proposed framework. (a)~Primary design parameters and the
    doping-dependent auxiliary quantities $\mu(N_\text{A})$, $V_\text{th}(N_\text{A})$.
    (b)~Metal--ferroelectric--metal--oxide--semiconductor gate stack, showing the internal
    amplified gate voltage $V_\text{GMOS}$ and the ferroelectric drop $V_\text{FE}$.
    (c)~Representative sub-60~mV/dec characteristics. (d)~Curated dataset of 100\,000 valid
    devices sampled at $V_\text{D}=0.5$ and $1.0$~V. (e)~1D-CNN trained on the sampled
    curves. (f)~Predicted device parameters.}
    \label{Fig:fig1ncfet}
\end{figure}
\begin{figure}[!h]
    \centering
    \includegraphics[width=\linewidth]{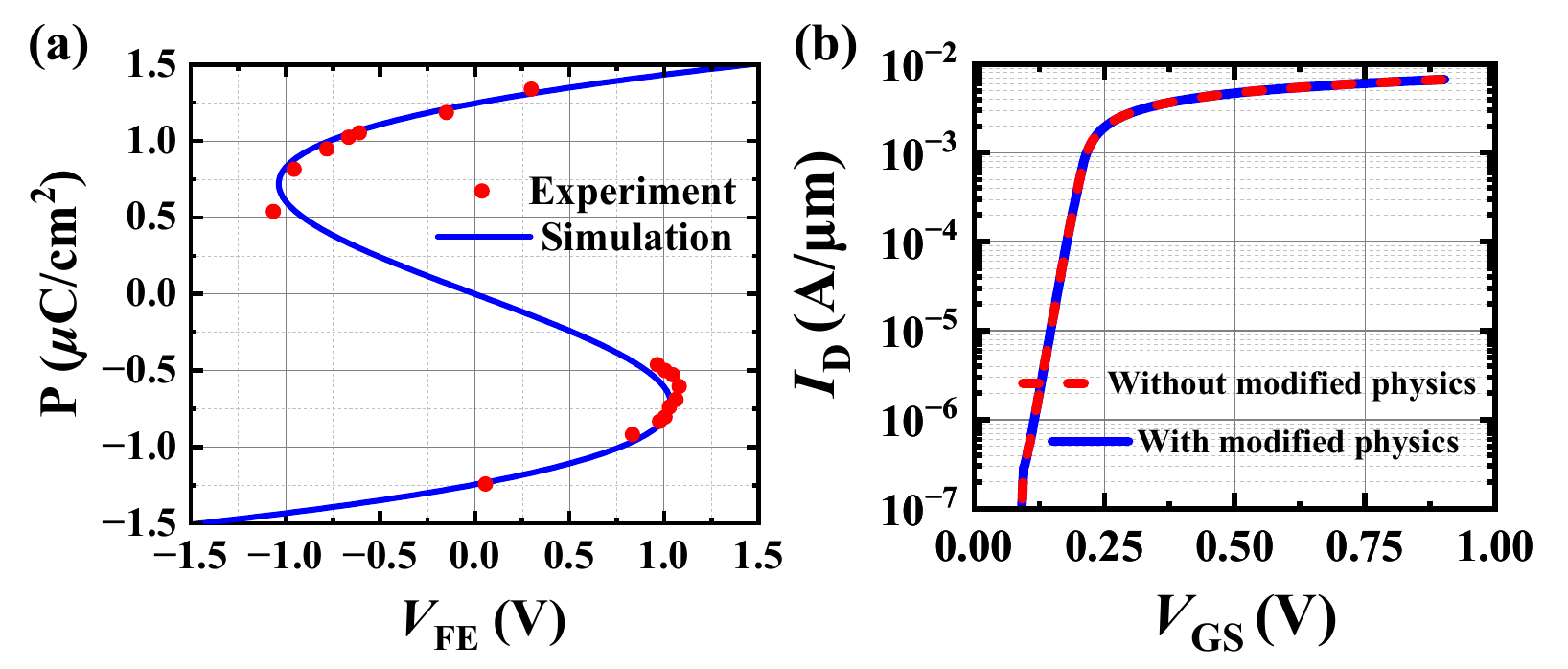}
    \caption{Calibration and validation of the compact model. (a)~Ferroelectric
    polarization--voltage (P--$V_\text{FE}$) hysteresis loop obtained from the
    Landau--Khalatnikov formulation (simulation) compared with experimental data~\cite{wahab2015nanohub}.
    (b)~$I_\text{D}$--$V_\text{GS}$ transfer characteristics with and without the
    modified physics, showing the effect of the doping-dependent threshold and mobility
    models.}
    \label{fig:calibration}
\end{figure}

Fig.~\ref{Fig:fig1ncfet} summarizes the methodology. We modeled the NCFET as a
metal--ferroelectric--metal--oxide--semiconductor gate stack using the Wahab--Alam
compact model~\cite{wahab2015nanohub} for the electrostatics, following the
Landau--Khalatnikov (L--K) formulation. The ferroelectric charge--voltage relationship
follows from the Landau free-energy expansion,
\begin{equation}
V_\text{FE} = 2\alpha\, t_\text{FE}\, Q
            + 4\beta\, t_\text{FE}\, Q^{3}
            + 6\gamma\, t_\text{FE}\, Q^{5}
\label{eq:landau}
\end{equation}
where $Q$ is the gate charge, $t_\text{FE}$ is the ferroelectric (FE) thickness, and
$\alpha$, $\beta$, $\gamma$ are the anisotropy (L--K) coefficients. The applied gate
voltage is $V_\text{GS}=V_\text{GMOS}+V_\text{FE}$, with $V_\text{GMOS}$ the
internal amplified MOS gate voltage and $V_\text{FE}$ the drop across the
FE layer; the voltage gain is
$A_\text{V} = (\mathrm{d}V_\text{GS}/\mathrm{d}V_\text{GMOS})^{-1}$. We chose HfSiO
for the ultra-thin FE layer and set the L--K coefficients directly from the
compact-model file; the resulting $\mathrm{P}$--$V_\mathrm{FE}$ hysteresis is
validated against experiment in Fig.~\ref{fig:calibration}(a). The inversion charge
uses a smooth (single-region) expression,
\begin{equation}
Q_\text{inv} = m\, C_\text{ox}\, \phi_t \,
\ln\!\left[\,1 + \exp\!\left(\frac{V_\text{GMOS}-V_\text{th}}{m\,\phi_t}\right)\right]
\label{eq:qinv}
\end{equation}
where $C_\text{ox}$ is the oxide capacitance, $\phi_t = k_BT/q$ the thermal
voltage, $m = 1 + C_\text{GMOS}/C_\text{ox}$ ($C_\text{GMOS}$ the effective
semiconductor/body capacitance) the body factor, and $V_\text{th}$ the
threshold voltage. The width-normalized drain current follows from the
saturation function,
\begin{equation}
I_\text{D} = Q_\text{inv}\, v_{x0}\, F_s,
\qquad
F_s = \frac{V_\text{D}/V_\text{DSAT}}
            {\left[\,1 + (V_\text{D}/V_\text{DSAT})^{\beta_\text{MOS}}\,\right]^{1/\beta_\text{MOS}}}
\label{eq:ids}
\end{equation}
with virtual-source injection velocity $v_{x0} = 1.595\times10^{7}~\mathrm{cm/s}$,
saturation-transition exponent $\beta_\text{MOS} = 1.8$, and saturation voltage
$V_\text{DSAT} = v_{x0} L_\text{g}/\mu$. The $I_\text{D}$--$V_\text{GS}$
characteristics were obtained by sweeping $V_\text{GMOS}$ at several drain voltages.
\begin{table}[!t]
\centering
\caption{Sampled NCFET Design Parameters and Ranges}
\label{tab:ranges}
\begin{tabular}{lccc}
\hline
Parameter & Symbol & Range & References\\
\hline
Ferroelectric thickness & $t_\text{FE}$ & $2$--$20$~nm & ~\cite{rassekh2020negative},~\cite{bidenko2018simulation} \\
Equiv. oxide thickness   & EOT          & $0.7$--$4.0$~nm & ~\cite{ando2012ultimate},~\cite{inproceedings} \\
Flat-band voltage        & $V_\text{fb}$ & $-1.0$ to $-0.2$~V & ~\cite{WuC},~\cite{Jiao2026}  \\
Channel doping           & $N_\text{A}$        & $10^{16}$--$10^{19}$~cm$^{-3}$ & ~\cite{darmis2021ferroelectric},~\cite{chowdhury2023simulation} \\
Gate length              & $L_\text{g}$        & $10$--$100$~nm & ~\cite{rassekh2020negative},~\cite{tripathi2025high} \\
\hline
\end{tabular}
\end{table}
The design comprises five primary parameters: $t_\text{FE}$, EOT, $V_\text{fb}$,
$N_\text{A}$, and $L_\text{g}$, whose ranges appear in
Table~\ref{tab:ranges}. The parameter space was explored by Latin hypercube
sampling (LHS) for uniform stratification across all five dimensions, with
$t_\text{FE}$ and $N_\text{A}$ sampled logarithmically and the rest
linearly, using a fixed random seed for reproducibility. Because $\mu$ and
$V_\text{th}$ are doping-dependent, they were not varied
independently. $V_\text{th}$ follows a short-channel model with charge sharing and
drain-induced barrier lowering (DIBL)~\cite{tsividis1999operation},
\begin{equation}
V_\text{th} = V_\text{fb} + 2\phi_F + \frac{Q_\text{dep}}{C_\text{ox}}
            - \Delta V_\text{WF}
            - \Delta V_\text{TL}
\label{eq:vth}
\end{equation}
\begin{equation}
\Delta V_\text{TL} = 2\beta_1 \frac{\varepsilon_s}{\varepsilon_\text{ox}}
                     \frac{\mathrm{EOT}_\text{eff}}{L_\text{g}}
                     (2\phi_F + V_\text{SB}) + \beta_2 V_\text{D}
\label{eq:dvtl}
\end{equation}
where $\phi_F$ is the Fermi potential, $Q_{dep} = \sqrt{2 \varepsilon_\text{s} \varepsilon_\text{0} q N_\text{A} (2\phi_F)}$ the depletion charge,
$\beta_1 = 1.59$ the charge-sharing coefficient, $\beta_2 = 0.5$ the DIBL
coefficient, and $V_\text{SB} = 0$. All electrostatic quantities were evaluated with
$\varepsilon_\text{ox} = 3.9$, $\varepsilon_\text{s} = 12$,
$n_\text{i} = 1.5\times10^{10}~\mathrm{cm^{-3}}$ and $T = 300$~K
($\phi_t = 25.875$~mV). The sampled EOT is the physical equivalent oxide
thickness; with an overlap-capacitance ratio
$r_C = C_\text{ov}/C_\text{ox} = 1/3$, both the gate capacitance and the
short-channel term were evaluated at the effective value
$\mathrm{EOT}_\text{eff} = (1+2r_C)\,\mathrm{EOT}$, so that
$C_\text{ox} = \varepsilon_\text{ox}\varepsilon_0/\mathrm{EOT}_\text{eff}$.
Here $\Delta V_\text{WF} = 1.11~\mathrm{V}$ is a constant work-function/flat-band
offset incorporating the $V_\text{fb}$ roll-off effect~\cite{vfbrolloff},
calibrated so the reference device
($N_\text{A} = 10^{19}~\mathrm{cm^{-3}}$, $L_\text{g} = 50~\mathrm{nm}$,
EOT $= 0.7~\mathrm{nm}$) yields $V_\text{th} = 0.34~\mathrm{V}$ at low drain bias;
with these constants, \eqref{eq:vth}--\eqref{eq:dvtl} reproduce the tabulated
$V_\text{th}$ of every generated device to within $0.2$~mV.
The nominal threshold at $V_\text{D} = 0$ is used for the gate
electrostatics, whereas the drain current at each bias uses the DIBL-shifted
threshold $V_\text{th}(V_\text{D})$. The doping-dependent mobility follows the
Arora model~\cite{aroramodel},
\begin{equation}
\begin{split}
\mu_\mathrm{A}(N) &= \mu_{\min} + \frac{\mu_{0}}{1+\left(N/N_\mathrm{ref}\right)^{a}},\\[2pt]
\mu &= \min\!\left[\,\mu_\mathrm{r}\,
      \frac{\mu_\mathrm{A}(N_\mathrm{A})}{\mu_\mathrm{A}(N_{0})},\;
      \mu_\mathrm{cap}\right]
\end{split}
\label{eq:mobility}
\end{equation}
with $\mu_{\min}=88$, $\mu_{0}=1252$~cm$^2$/V$\cdot$s, $N_\mathrm{ref}=1.26\times10^{17}$~cm$^{-3}$,
$a=0.88$, $N_{0}=10^{19}$~cm$^{-3}$, $\mu_\mathrm{r}=295$~cm$^2$/V$\cdot$s and
$\mu_\mathrm{cap}=1400$~cm$^2$/V$\cdot$s. The ratio $\mu_\mathrm{A}(N_\mathrm{A})/\mu_\mathrm{A}(N_{0})$
retains the doping dependence of the bulk Arora fit, while the prefactor $\mu_\mathrm{r}$
calibrates the mobility to the reference device, a fixed scaling of $2.585$
that lumps the thin-body and universal-mobility degradation not captured by the fit.
The cap is inactive over the retained design space, where $\mu\leq509$~cm$^2$/V$\cdot$s. The subthreshold swing ($SS$) was extracted by linear
interpolation in $\log_{10}(I_\text{D})$ between the $10^{-6}$ and
$10^{-4}~\mathrm{A/\mu m}$ levels. Fig.~\ref{fig:calibration}(b) benchmarks the
physics-modified model against the base model.

All simulations were performed at $T = 300~\mathrm{K}$, sweeping $V_\text{GMOS}$
from $-2$ to $2~\mathrm{V}$ over ten drain biases
$V_\text{D} \in \{0.1,\ldots,1.0\}~\mathrm{V}$ to recover the gate-length signal.
Each candidate device had to satisfy three physics-based filters at every drain bias:
(1)~a threshold window $-0.3~\mathrm{V} \le V_\text{th} \le 1.2~\mathrm{V}$~\cite{Koppinen_2013,picos2021};
(2)~capacitance matching for hysteresis-free operation, $|C_\text{FE}| > C_\text{GMOS}$;
and (3)~sub-Boltzmann operation, $0 < $SS$ < 60~\mathrm{mV/dec}$ with voltage
gain $A_\text{V} > 1$ at the onset of the sweep. Devices failing any criterion at any
drain bias were discarded, yielding a curated dataset of 100\,000 stable,
sub-60~mV/decade NCFETs.

The dataset was stored in four files holding the five design inputs,
the derived quantities $\mu$ and $V_{\mathrm{th}}$, and the simulated curves
($V_{\mathrm{GMOS}}$, $V_{\mathrm{GS}}$, $I_\text{D}$, $A_\text{V}$) at
$V_\text{D}\in\{0.5,\,1.0\}~\mathrm{V}$. Since $V_{\mathrm{GMOS}}$ is shared across
all cases for a given sampling density, it carries no device-specific information and
was excluded from the input, leaving six device-dependent channels per case.
To assess robustness across resolutions, it was generated for
$M\in\{5,10,20,50\}$ points per curve using identical preprocessing,
architecture, and training. For each density, stable and complete cases were split
80/10/10 by case identifier into training, validation, and test sets, so that all
curves of a device belong to one subset and no leakage occurs between training
and evaluation. Because $I_\text{D}$ and $A_\text{V}$ span many orders of magnitude,
both were compressed as $\log_{10}(\max(\cdot,\delta))$ with a floor
$\delta=10^{-30}$, while $V_{\mathrm{GS}}$ was kept linear; each channel was then
standardized using training-set statistics only, stored for use at inference.
\begin{figure*}[!t]
    \centering
    \includegraphics[width=1.0\linewidth]{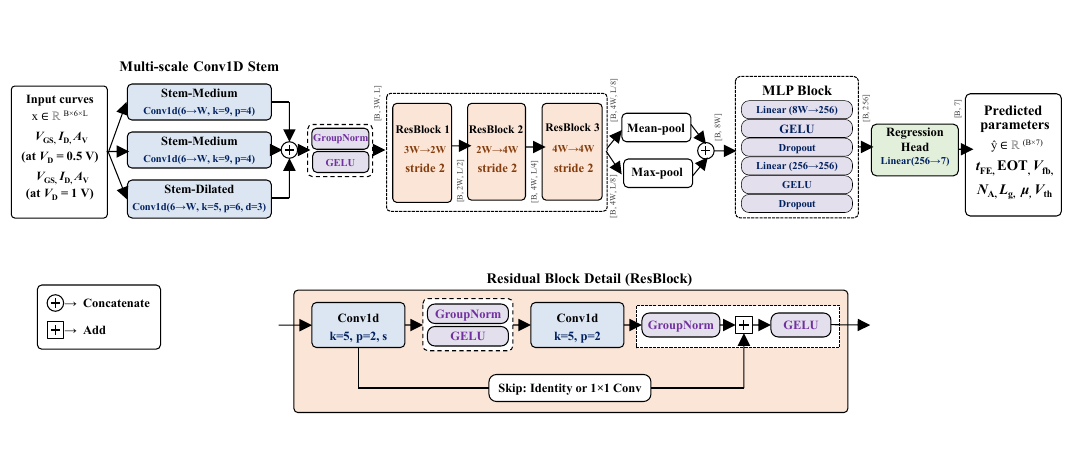}
    \caption{Proposed multi-scale 1D-CNN architecture for extracting device parameters
    from measured $I_\text{D}$--$V_\text{GS}$ and $A_\text{V}$--$V_\text{GS}$ characteristics. The input is a six-channel sequence
    ($x \in \mathbb{R}^{B\times 6\times L}$) formed from the $I_\text{D}$--$V_\text{GS}$
    and $A_\text{V}$-$V_\text{GS}$ curves at two drain biases ($V_\text{D} = 0.5$~V, $V_\text{D} = 1$~V) that outputs seven predicted device parameters (with auxiliary targets)
    $\hat{y} \in \mathbb{R}^{B\times7}$: ferroelectric layer thickness ($t_\text{FE}$),
    equivalent oxide thickness (EOT), flat-band voltage ($V_\text{fb}$), doping
    concentration ($N_\text{A}$), gate length ($L_\text{g}$), mobility ($\mu$), and
    threshold voltage ($V_\text{th}$).}
    \label{fig:dl_architecture}
\end{figure*}
As shown in Fig.~\ref{fig:dl_architecture}, the framework casts NCFET inverse design
as a multi-output regression that maps the sampled $I_\text{D}$--$V_\text{GS}$
and $A_\text{V}$--$V_\text{GS}$ characteristics directly to device parameters,
replacing iterative sweep-based optimization. For each device, the three retained
channels at both biases are stacked into a six-channel input,
\begin{equation}
\begin{split}
\mathbf{X}_i = [&V_{\mathrm{GS}}^{0.5},\; \log_{10}(I_\text{D}^{0.5}),\; \log_{10}(A_\text{V}^{0.5}),\\
                 &V_{\mathrm{GS}}^{1.0},\; \log_{10}(I_\text{D}^{1.0}),\; \log_{10}(A_\text{V}^{1.0})]
\end{split}
\end{equation}
with $\mathbf{X}_i\in\mathbb{R}^{6\times M}$, the two biases improving
identifiability. The regression target combines the five structural variables with
two auxiliary quantities,
\begin{equation}
\mathbf{y}_i = [t_{\mathrm{FE}},\; \mathrm{EOT},\; V_{\mathrm{fb}},\; \log_{10}N_\text{A},\; L_\text{g},\; \mu,\; V_{\mathrm{th}}]_i
\end{equation}
where the first five entries are the inverse-design targets and $\mu$, $V_{\mathrm{th}}$
are auxiliary targets that encourage physically meaningful latent representations.

A 1D residual CNN suits this input because the channels are ordered sequences along
the gate-voltage axis: small kernels resolve steep-slope and threshold-region
features while larger, dilated kernels capture long-range trends. The network begins
with three parallel stems, $\mathrm{Conv1D}_{k=3}$, $\mathrm{Conv1D}_{k=9}$, and
$\mathrm{Conv1D}_{k=5,\,d=3}$, whose outputs are concatenated, group-normalized, and
GELU-activated into a multi-scale feature map. Three residual blocks follow, each
with two $k=5$ convolutions, group normalization, GELU, and an identity or $1\times1$
skip projection; strided convolutions progressively shorten the sequence while
widening the channel dimension. Global average and maximum pooling are then
concatenated and passed to a fully connected head with dropout, giving the
standardized seven-output estimate $\widehat{\mathbf{y}}$.

Because the outputs differ in physical meaning and sensitivity, the network
was trained with an uncertainty-weighted multi-task objective. With $\widehat{y}_{i,k}$
and $y_{i,k}$ the predicted and true standardized values of output $k$, the
per-target mean-squared error (MSE) is
\begin{equation}
\mathcal{L}_k = \frac{1}{B}\sum_{i=1}^{B}\left(\widehat{y}_{i,k}-y_{i,k}\right)^2 
\end{equation}
with $B$ the mini-batch size, and the total loss is
\begin{equation}
\mathcal{L} = \sum_{k=1}^{K}\left[\exp(-s_k)\mathcal{L}_k + s_k\right]
\end{equation}
where $K=7$ and $s_k$ is a learnable log-variance parameter for task $k$. This
automatically balances each output, down-weighting harder-to-regress targets and
avoiding manual coefficient tuning. The objective
was minimized with AdamW (initial learning rate $5\times10^{-4}$, weight decay
$10^{-4}$), cosine annealing, gradient clipping, and dropout of $0.1$, with the
validation set used for model selection via the per-output coefficient of
determination,
\begin{equation}
R_k^2 = 1 - \frac{\sum_i (y_{i,k}-\widehat{y}_{i,k})^2}{\sum_i (y_{i,k}-\bar{y}_k)^2}
\end{equation}
At inference, the sampled curves were transformed with the same logarithmic and
standardization operations, the network predicted the parameter vector, and the
result mapped back to physical units by inverting the standardization and
$\log_{10}(N_\text{A})$ mapping. Each predicted design was re-evaluated with the
compact NCFET model, and only solutions satisfying capacitance matching,
hysteresis-free operation, and the target steep-slope criterion were retained. The
network therefore acts as a fast inverse-design engine, while the physics-based model
is the verification stage.

\section{Results and Discussion}
\begin{figure*}[!t]
    \centering
    \includegraphics[width=\linewidth]{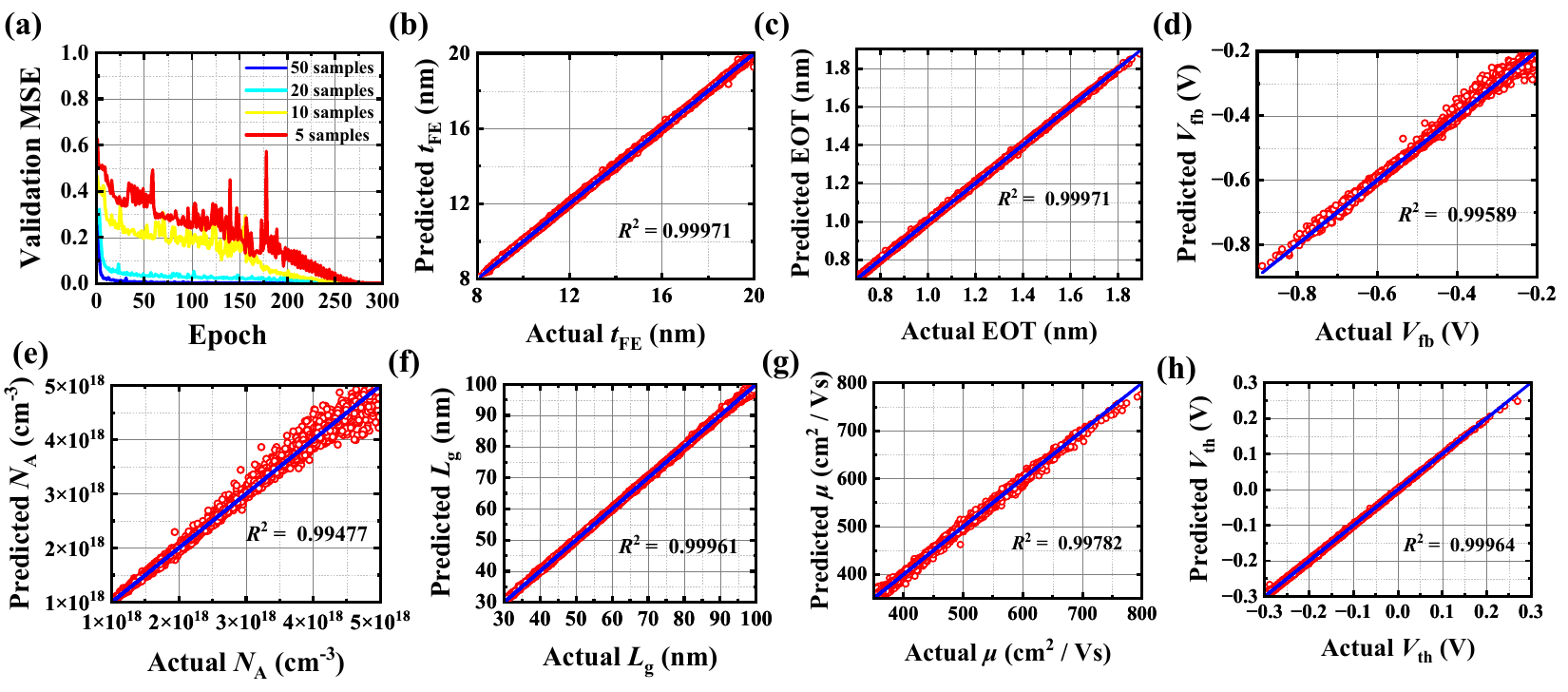}
    \caption{Training convergence and inverse-design accuracy of the proposed framework.
    (a)~Validation mean-squared error (MSE) versus training epoch for 50, 20, 10, and 5
    samples per curve. (b)--(h)~Predicted versus actual correlation plots for $t_\text{FE}$, EOT, $V_\text{fb}$, $N_\text{A}$, $L_\text{g}$, $\mu$, and
    $V_\text{th}$, with the corresponding coefficient-of-determination ($R^2$) values (for 5 samples per curve).
    The proposed model achieves $R^2>0.99$ for all design parameters.}
    \label{fig:accuracy}
\end{figure*}

Fig.~\ref{fig:accuracy} summarizes the training behavior and the inverse-extraction
accuracy of the proposed network. Fig.~\ref{fig:accuracy}(a) shows the validation MSE
against training epoch for the four sampling densities, while
Fig.~\ref{fig:accuracy}(b)--(h) compare the predicted and actual values of the seven
targets on the 10\,000-device held-out test set for the sparsest case, $M=5$. In every
panel the points cluster tightly along the ideal $y=x$ line over the full sampled
range, indicating that the network recovers the design parameters without systematic
bias.
\begin{table}[!t]
\centering
\caption{Convergence Behavior Versus Sampling Density}
\label{tab:convergence}
\begin{tabular}{ccccc}
\hline
Samples & \multicolumn{2}{c}{Epochs to reach} & Train & Val.\\
\cline{2-3}
per curve, $M$ & $R^2>0.99$ & $R^2>0.995$ & MSE & MSE\\
\hline
50 & 24  & 55  & $1.8\times10^{-3}$ & $1.1\times10^{-3}$\\
20 & 220 & 265 & $3.6\times10^{-3}$ & $2.3\times10^{-3}$\\
10 & 242 & 253 & $3.2\times10^{-3}$ & $1.0\times10^{-3}$\\
5  & 260 & 273 & $4.9\times10^{-3}$ & $1.6\times10^{-3}$\\
\hline
\end{tabular}
\end{table}
All four models converged to a comparable final error, but the number of epochs
required grew sharply as the curves were sampled more coarsely. As listed in
Table~\ref{tab:convergence}, the mean validation $R^2$ exceeded 0.99 after
24 epochs at $M=50$ but only after 260 at $M=5$, within a 300-epoch budget with
best-checkpoint selection. This behavior
is consistent with the underlying physics: a dense sweep resolves the subthreshold
transition and the $A_\text{V}$ peak explicitly, so the network can regress the
parameters from local curve features, whereas a sparse sweep forces the same
information to be inferred from the global curve shape, which the optimizer recovers
only after prolonged training. The resulting trade-off is therefore between per-device
simulation or measurement cost and training time rather than final accuracy, since the
best validation MSE remained in the $10^{-3}$ range for all four densities.
\begin{table}[!t]
\centering
\setlength{\tabcolsep}{4pt}
\caption{Test-Set $R^2$ for All Targets Versus Sampling Density}
\label{tab:r2}
\begin{tabular}{lcccc}
\hline
& \multicolumn{4}{c}{Samples per curve, $M$}\\
\cline{2-5}
Parameter & 50 & 20 & 10 & 5\\
\hline
$t_\text{FE}$   & 0.99991 & 0.99977 & 0.99979 & 0.99971\\
EOT             & 0.99990 & 0.99975 & 0.99979 & 0.99971\\
$V_\text{fb}$   & 0.99880 & 0.99341 & 0.99752 & 0.99589\\
$N_\text{A}$    & 0.99910 & 0.99294 & 0.99742 & 0.99477\\
$L_\text{g}$    & 0.99977 & 0.99957 & 0.99964 & 0.99961\\
$\mu$           & 0.99593 & 0.99535 & 0.99861 & 0.99782\\
$V_\text{th}$   & 0.99991 & 0.99978 & 0.99980 & 0.99964\\
\hline
\end{tabular}
\end{table}
Table~\ref{tab:r2} lists the per-parameter $R^2$ on the held-out test set for all four
densities. Every target remained above 0.9929, and the five primary design parameters
stayed above 0.99 even when only five points per curve were supplied, confirming that
the framework tolerates a tenfold reduction in sampling density with negligible loss of
extraction fidelity. The geometric parameters $t_\text{FE}$, EOT, and $L_\text{g}$ were
recovered most accurately ($R^2 \ge 0.99957$ throughout) because they control the
capacitance ratio and the saturation voltage, and hence leave distinct signatures on
both the amplification peak and the drain-bias dependence of the transfer curves. The
lowest accuracies were obtained for $V_\text{fb}$ and $N_\text{A}$, which is expected
from~(\ref{eq:vth}): $V_\text{fb}$ shifts the threshold directly, while $N_\text{A}$
shifts it through $2\phi_F$ and $Q_\text{dep}$, so a change in one can be partially
compensated by the other. Including $\mu$ and $V_\text{th}$ as auxiliary targets and
sampling at two drain biases suppresses, but does not entirely remove this weak
degeneracy.

\begin{figure*}[!t]
    \centering
    \includegraphics[width=\linewidth]{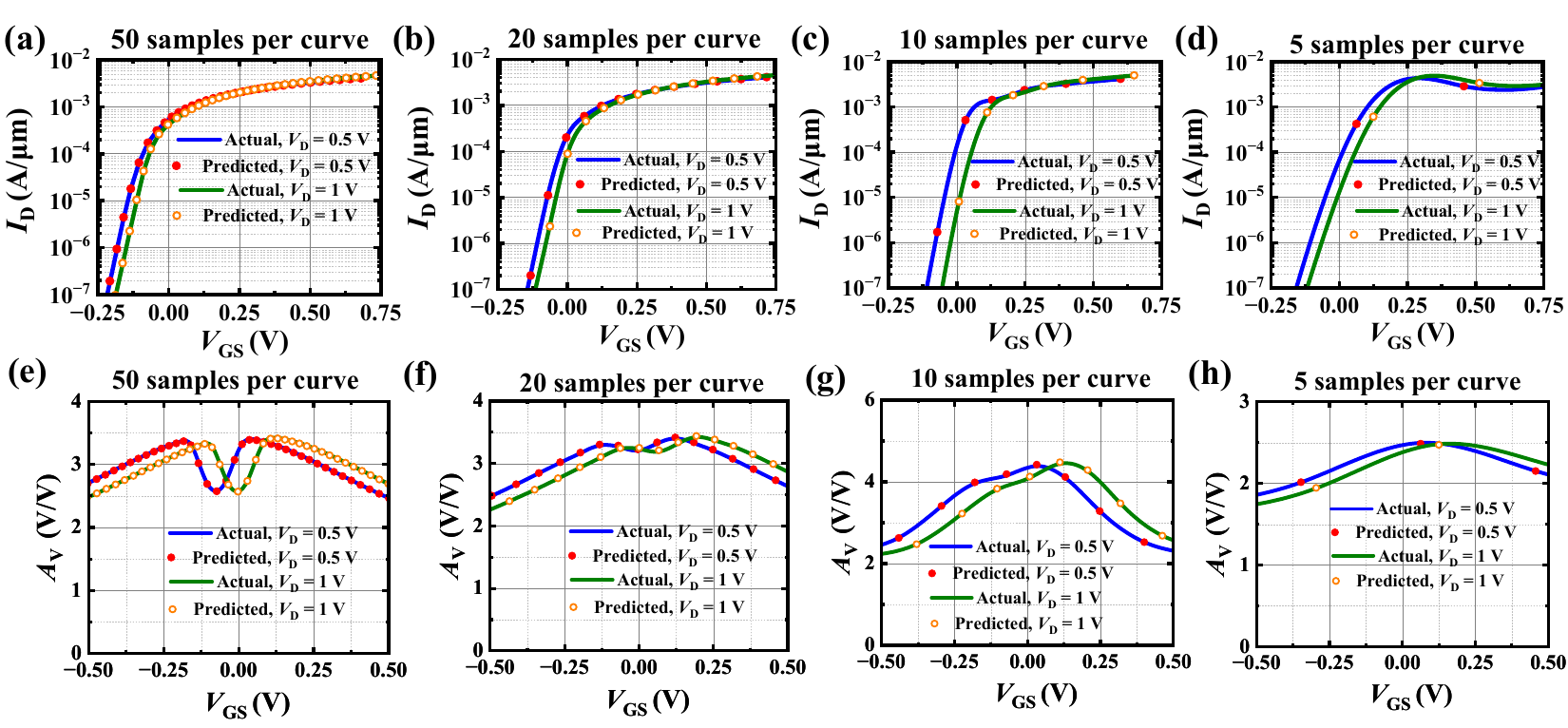}
    \caption{Reconstruction of the electrical characteristics of held-out test devices from
    the extracted parameters. (a)--(d)~$I_\text{D}$--$V_\text{GS}$ and
    (e)--(h)~$A_\text{V}$--$V_\text{GS}$ curves for 50, 20, 10, and 5 samples per curve,
    respectively, at $V_\text{D}=0.5$ and $1.0$~V. Solid lines are the actual compact-model
    characteristics rendered by spline interpolation of the sampled points; markers are the
    same quantities regenerated from the predicted parameters. Panels (a),~(b),~(e),~(f)
    correspond to device~D1, (c),~(g) to D2, and (d),~(h) to D3 (Table~\ref{tab:case_recon}).}
    \label{fig:curve_reconstruction}
\end{figure*}

Fig.~\ref{fig:curve_reconstruction} verifies the extraction in the forward direction. For
each sampling density the seven parameters (with auxiliary targets) were predicted from the sampled characteristics
of a held-out device, returned to the compact model, and the $I_\text{D}$ and $A_\text{V}$
points regenerated at the same gate biases, so that any error appears as a marker displaced
from its curve. Fewer than $M$ markers are visible because the panels are clipped to
$10^{-7}$--$10^{-2}$~A/$\mu$m in $I_\text{D}$ and $|V_\text{GS}|\le0.50$~V in $A_\text{V}$;
points outside this window lie on the deep-subthreshold floor (down to
$\sim\!10^{-19}$~A/$\mu$m), where the current is neither measurable nor resolvable on the
plotted scale. Since the dataset was re-partitioned independently for each $M$, the first
test case indexes a different device across the columns: D1 is shared by $M=50$ and 20,
whereas $M=10$ and 5 correspond to D2 and D3. The panels therefore probe three distinct
points of the design space, spanning $t_\text{FE}=11.7$--$19.1$~nm and
$L_\text{g}=53$--$93$~nm, which makes the agreement a statement about the design space
rather than about a single favorable device.

\begin{table*}[!t]
\centering
\setlength{\tabcolsep}{3pt}
\caption{Actual and Predicted Parameters and Extracted Subthreshold Swing of the
Reconstructed Test Devices of Fig.~\ref{fig:curve_reconstruction}. D1 is the same device
for $M=50$ and $M=20$, whereas D2 and D3 are distinct, since the test split is redrawn for
each $M$. The error is relative for $t_\text{FE}$, EOT, $N_\text{A}$, $L_\text{g}$, and
$\mu$, and absolute for $V_\text{fb}$, $V_\text{th}$, and $SS$, since these quantities
change sign or are compared against a fixed limit; the unit of each error entry is given in
the last parentheses of the corresponding row label}
\label{tab:case_recon}
\scriptsize
\begin{tabular*}{\textwidth}{@{\extracolsep{\fill}}lcccccccccccc@{}}
\hline
& \multicolumn{3}{c}{$M=50$ (D1)} & \multicolumn{3}{c}{$M=20$ (D1)} & \multicolumn{3}{c}{$M=10$ (D2)} & \multicolumn{3}{c}{$M=5$ (D3)}\\
\cline{2-4}\cline{5-7}\cline{8-10}\cline{11-13}
Parameter (unit, err.\ unit) & Actual & Pred. & Err. & Actual & Pred. & Err. & Actual & Pred. & Err. & Actual & Pred. & Err.\\
\hline
$t_\text{FE}$ (nm, \%)                       & 19.115 & 19.097 & $-0.10$ & 19.115 & 19.124 & $+0.04$ & 17.192 & 17.190 & $-0.01$ & 11.722 & 11.770 & $+0.41$\\
EOT (nm, \%)                                 & 1.6080 & 1.6084 & $+0.02$ & 1.6080 & 1.6058 & $-0.14$ & 1.2901 & 1.2870 & $-0.24$ & 1.1171 & 1.1253 & $+0.73$\\
$V_\text{fb}$ (V, mV)                        & $-0.3154$ & $-0.3166$ & $-1.2$ & $-0.3154$ & $-0.2818$ & $+33.6$ & $-0.3466$ & $-0.3515$ & $-4.9$ & $-0.2015$ & $-0.2147$ & $-13.3$\\
$N_\text{A}$ ($10^{18}$\,cm$^{-3}$, \%)      & 3.429 & 3.430 & $+0.04$ & 3.429 & 3.226 & $-5.93$ & 4.518 & 4.562 & $+0.98$ & 1.826 & 1.895 & $+3.76$\\
$L_\text{g}$ (nm, \%)                        & 53.067 & 53.055 & $-0.02$ & 53.067 & 52.730 & $-0.63$ & 75.211 & 75.161 & $-0.07$ & 92.904 & 93.192 & $+0.31$\\
$\mu$ (cm$^2$/V$\cdot$s, \%)                 & 395.15 & 394.96 & $-0.05$ & 395.15 & 403.78 & $+2.18$ & 360.52 & 360.05 & $-0.13$ & 508.54 & 500.97 & $-1.49$\\
$V_\text{th}$ (V, mV)                        & $-0.0852$ & $-0.0863$ & $-1.1$ & $-0.0852$ & $-0.0875$ & $-2.3$ & 0.0468 & 0.0456 & $-1.2$ & $-0.1199$ & $-0.1193$ & $+0.5$\\
\hline
$SS$ at $V_\text{D}=0.5$~V (mV/dec)          & 45.56 & 45.68 & $+0.12$ & 43.98 & 43.69 & $-0.29$ & 40.67 & 40.44 & $-0.23$ & 54.52 & 54.77 & $+0.25$\\
$SS$ at $V_\text{D}=1.0$~V (mV/dec)          & 40.81 & 40.96 & $+0.15$ & 41.45 & 41.32 & $-0.13$ & 43.04 & 42.71 & $-0.33$ & 58.27 & 58.52 & $+0.25$\\
\hline
\end{tabular*}
\end{table*}

Table~\ref{tab:case_recon} lists the actual and predicted parameters of the reconstructed
devices. The geometric and transport parameters were recovered to within $0.73\%$ for
$t_\text{FE}$ and EOT, $0.63\%$ for $L_\text{g}$, and $2.2\%$ for $\mu$, and the
threshold-related quantities to within $34$~mV, for every density. The largest deviations
occurred at $M=20$, where $V_\text{fb}$ was overestimated by $33.6$~mV and $N_\text{A}$
underestimated by $5.9\%$ for the same device that $M=50$ reproduced to $1.2$~mV and
$0.04\%$. This is not a random outlier: $V_\text{fb}$ and $N_\text{A}$ are the two weakest
targets at $M=20$ in Table~\ref{tab:r2} as well, and the two errors are of opposite sign,
which is the signature of the compensation contained in~(\ref{eq:vth}) --- a positive shift
in $V_\text{fb}$ is offset by the reduction of $2\phi_F$ and $Q_\text{dep}$ that follows
from a lower $N_\text{A}$. The residual $V_\text{th}$ error is accordingly only $2.3$~mV,
and Fig.~\ref{fig:curve_reconstruction}(b) and (f) show no visible displacement of the
markers. The practical implication is that the network resolves the electrostatics of the
gate stack more sharply than it resolves the individual contributions to the flat-band
condition, so $V_\text{fb}$ and $N_\text{A}$ should be interpreted jointly rather than
independently when the sampling is sparse. Across the plotted window the regenerated
markers deviate from the actual curves by at most $4.2\%$ in $I_\text{D}$ ($<0.02$~decade
on the logarithmic scale) and $0.9\%$ in $A_\text{V}$, including the $M=5$ case, confirming
that a five-point transfer sweep at two drain biases retains sufficient information to
reconstruct the full characteristics. We also extracted $SS$ from both the actual and the regenerated
characteristics. As listed in Table~\ref{tab:case_recon}, all three devices operate below the Boltzmann limit at both
drain biases, with actual swings of $40.8$--$45.6$~mV/dec for D1, $40.7$--$43.0$~mV/dec for
D2, and $54.5$--$58.3$~mV/dec for D3, the last lying closest to the limit because its
thinner ferroelectric ($t_\text{FE}=11.7$~nm) provides the weakest internal amplification.
Despite the residual parameter errors, every predicted parameter set still yielded a
$<60$~mV/dec design; the extraction error being at least four times smaller than the
margin to the Boltzmann limit even for D3. The steep-slope figure of merit is thus
preserved by the inverse model, not merely the numerical parameter values.
\section{Conclusion}
In this work, we presented a deep learning-based automated parameter-extraction framework for
ultra-thin HfSiO-based negative-capacitance field-effect transistors, in which a
multi-scale one-dimensional residual convolutional network recovers the five primary
design parameters, together with $\mu$ and $V_\text{th}$ as auxiliary targets, from
sparsely sampled $I_\text{D}$--$V_\text{GS}$ and $A_\text{V}$--$V_\text{GS}$
characteristics at two drain biases. Across sampling densities of 50, 20, 10, and 5
points per curve, all seven targets were recovered with $R^2>0.99$ on the held-out test
set, the geometric parameters being the most accurate. A tenfold reduction in sampling
density increased the epochs required for convergence from 24 to 260, but left the final
validation error and the extraction accuracy essentially unchanged, so that sparse
sampling costs training time rather than fidelity. Returning the predicted parameters to
the compact model reproduced the characteristics to within $4.2\%$ in $I_\text{D}$ and
$0.9\%$ in $A_\text{V}$, and the recomputed subthreshold swing agreed with its actual
value to within $0.33$~mV/decade at both drain biases. The extraction error is thus
smaller than the margin by which the steep-slope criterion is satisfied: a device
identified as sub-Boltzmann from the predicted parameters is also sub-Boltzmann in the
compact model. Since the underlying compact model is
calibrated against experimental ferroelectric data, a stable, hysteresis-free steep-slope
NCFET can be specified directly from as few as five $I_\text{D}$--$V_\text{GS}$ and
$A_\text{V}$--$V_\text{GS}$ points acquired at two drain biases, replacing the trial-and-error
sweeps on which conventional NCFET design relies.


\printbibliography




\end{document}